\documentclass[a4paper,11pt]{article}
\usepackage[a4paper,margin=2.5cm]{geometry}
\usepackage{amsmath,amssymb,bm,booktabs,array,graphicx,float,microtype,enumitem,xcolor,setspace,caption,hyperref,bookmark}
\newcommand{\FloatBarrier}{\clearpage}
\graphicspath{{figures/}}
\hypersetup{colorlinks=true,linkcolor=black,citecolor=black,urlcolor=blue,pdftitle={SiliCatrix: Closed-Loop Structure Discovery and Agent-Guided Doping Design}}
\begin{document}
\title{\textbf{SiliCatrix: Closed-Loop Structure Discovery and Agent-Guided Doping Design}}
\author{Yang Zhang \and Jiale Han$^{*}$\\[0.8em]
{\small EcoMatrix Inc., Beijing, 100094, P.R. China}\\[0.2em]
{\small Correspondence: jialeh@ecomatrixai.com}}
\date{}\maketitle
\begin{abstract}
Generative models expand the structural space accessible to materials discovery, while exploration of unfamiliar configurations requires energy evaluation models to improve as new data become available. Here we present SiliCatrix, a closed-loop computational framework integrating conditional crystal generation, machine-learning force-field relaxation, density functional theory (DFT) feedback, and a scientific agent to connect phase discovery in calcium silicates and calcium aluminosilicates with targeted doping design. During iteration, first-principles feedback updates the generative distribution and refines the force field; after exploration, formation energies are collected to construct a unified final reference convex hull. Ten rounds of exploration in Ca--Si--O enrich low-energy candidates at later stages, improve the DFT screening hit rate, and extend sampling into oxygen-deficient compositions and local environments sparsely represented in the reference data. Extension to quaternary Ca--Al--Si--O identifies five generated structures on the joint first-principles convex hull, while cumulative fine-tuning reduces the energy and force root-mean-square errors on a fixed evaluation set by 39.5\% and 24.6\%, respectively. The agent further orchestrates reusable atomistic computational skills to screen eight dopant species across five cement clinker hosts, revealing host-dependent exchange energies, site preferences, and local structural accommodation.

\smallskip\noindent\textbf{Keywords:} crystal generation; silicates; iterative learning; machine-learning force fields; doping energetics; scientific agents
\end{abstract}

\section{Introduction}\label{sec:intro}
Materials discovery depends on both the ability to propose new crystal structures and the reliable assessment of their thermodynamic stability. High-throughput computational databases such as Materials Project, OQMD, AFLOW, and Alexandria provide extensive structural and energetic references\cite{materialsproject,oqmd,aflow,alexandria}, but their coverage is shaped by existing experiments, structural prototypes, and computational strategies. Metastable phases and unconventional compositions further enlarge the space of materials that can be explored\cite{metastability,structureprediction}. Moving into regions sparsely covered by reference data requires the continued proposal of new configurations and first-principles information for evaluating their energies and stability.

Conditional crystal generation models and machine-learning force fields provide complementary capabilities. Diffusion-based generators can propose lattices, atomic coordinates, and elemental assignments based on learned structural priors\cite{mattergen,cdvae,diffcsp}, while machine-learning force fields enable rapid relaxation and preliminary energy screening\cite{dpa4,mace,mattersim,chgnet,dpa2}. Errors in a force field affect candidate stability rankings. Active learning addresses this issue by selecting new configurations for first-principles calculations and feeding the resulting labels back into model updates\cite{matbench,activelearning,gnome}. The co-evolution of data and models extends this feedback across generation, evaluation, and refinement\cite{coevolution}. In each round, DFT-evaluated structures enrich the generator's training distribution, while their energies and atomic forces refine the force field. Structural exploration and energy assessment thus form a continuously updated loop. At the end of exploration, all formation energies are assembled to construct a final convex hull against competing phases.

Calcium silicates and calcium aluminosilicates offer a rich compositional and structural space for examining this process. Their crystals combine diverse Ca--O coordination environments with Si--O units comprising isolated tetrahedra, chains, sheets, and three-dimensional frameworks. The introduction of Al adds further degrees of freedom associated with cation environments and network substitutions\cite{liebau,taylor}. Here the search also encompasses oxygen-deficient compositions beyond conventional oxide stoichiometries, bringing different coordination and bonding environments into one exploration. Local descriptors such as SOAP provide a common representation for comparing these environments\cite{soap}. Changes in candidate energy distributions, local-environment sampling, and model errors across rounds provide complementary measures of the co-evolution of structure search and energy evaluation.

Beyond host-phase discovery, applications of silicates raise questions about site-specific chemical control. How does a dopant's substitution preference depend on the host crystal and its local atomic sites? Clinker polymorphism and impurity substitution modify local chemical environments, and previous first-principles studies have examined how substitutions affect the electronic structure and reactivity of calcium silicates\cite{clinkerreview,alite,reactivity}. Comparing substitution configurations involves inequivalent sites, compositional conservation, and charge-compensation schemes\cite{defects}, requiring repeated preparation of supercells, site enumeration, relaxation, and local-geometry analysis. Materials-analysis software and reusable atomistic computational skills provide callable tools for these operations\cite{pymatgen,atomisticskills}. Tool-augmented scientific agents can orchestrate multistep computational and experimental tasks\cite{coscientist,chemcrow}. Applied to silicate substitution, these capabilities enable systematic comparisons across hosts under consistent simulation settings and chemical-reservoir conventions.

In this work, SiliCatrix connects closed-loop phase discovery in compositional space with doping design within selected hosts (Fig.~\ref{fig:workflow}). First, ten exploration rounds in ternary Ca--Si--O are analyzed through candidate energies, local environments, DFT screening hit rates, and the evolving errors of DPA-4, MACE, and MatterSim. Next, the workflow is expanded to quaternary Ca--Al--Si--O, identifying five generated structures on the joint DFT convex hull and characterizing three aluminosilicates by phonon and electronic-band calculations. Cumulative fine-tuning reduces energy and force root-mean-square errors on a fixed evaluation set by 39.5\% and 24.6\%, respectively. Finally, agent-orchestrated atomistic skills screen eight dopant species in five cement clinker hosts and compare inequivalent-site preferences and local structural responses.

SiliCatrix organizes candidate discovery, model updating, and site-specific substitution into one computational workflow. First-principles feedback links newly sampled structures to model refinement, while agent orchestration combines host preparation, substitution, relaxation, and analysis into reusable execution sequences. This establishes a common computational route from exploration in composition space to targeted modification within selected host phases, supporting the design of cement clinker and related silicate materials.

\section{Results}\label{sec:results}
\subsection{A discovery loop connecting structure generation and atomistic refinement}\label{subsec:domain-adapt}
\begin{figure}[htbp]\centering
\includegraphics[width=\textwidth]{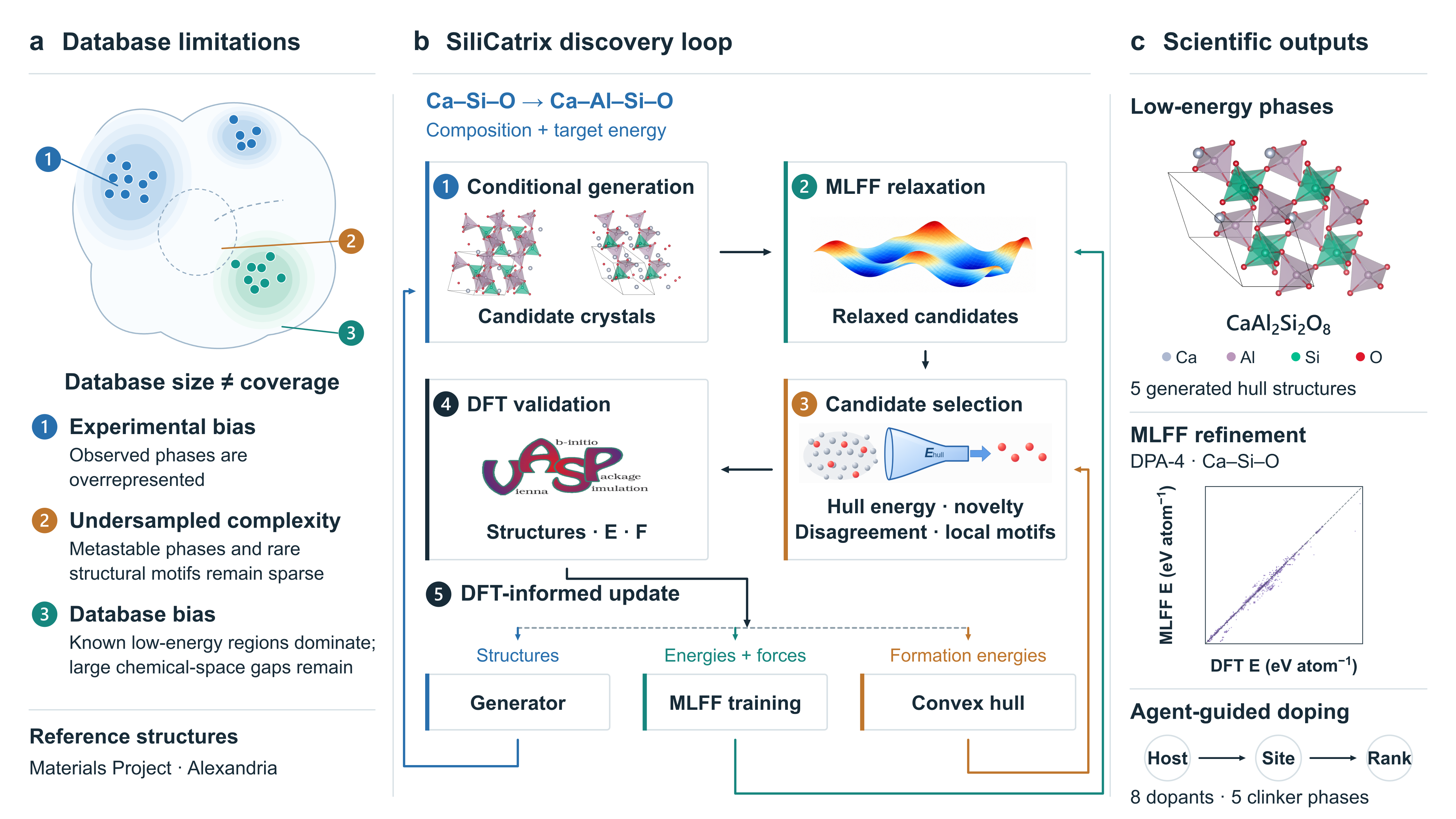}
\caption{\textbf{SiliCatrix connects crystal generation, DFT feedback, and dopant screening.} \textbf{a}, Database coverage motivating structural exploration. \textbf{b}, Conditional generation, force-field relaxation, candidate selection, and DFT evaluation. Structures, energies, and forces iteratively update the generator and force field; formation energies are assembled after exploration to construct the final convex hull. \textbf{c}, Representative outputs comprising a CaAl$_2$Si$_2$O$_8$ candidate, comparisons of predicted and reference energies during iteration, and agent-guided host preparation, site selection, and dopant ranking.}
\label{fig:workflow}\end{figure}

Existing databases provide structural and energetic references for materials discovery, although their coverage is influenced by accumulated experimental knowledge and known structural prototypes. Established low-energy crystalline phases occupy much of the reference space, whereas metastable configurations, rare structural motifs, and unconventional stoichiometries are sampled more sparsely (Fig.~\ref{fig:workflow}a)\cite{alexandria,metastability,structureprediction}. SiliCatrix combines conditional candidate generation with iterative updating of both generative and evaluative models to expand the accessible reference space (Fig.~\ref{fig:workflow}b). Target compositions and energies relative to a convex hull guide the diffusion model in proposing crystal configurations. A machine-learning force field then rapidly relaxes these structures to local minima on its potential-energy surface.

Candidate selection combines four complementary criteria. Predicted energy above the convex hull prioritizes low-energy configurations; structural novelty reduces repeated sampling; disagreement among model predictions identifies configurations suitable for additional first-principles labeling; and local coordination motifs maintain exploration across different connectivity types. Together, these criteria connect stability screening, information acquisition, and structural coverage, allowing the DFT budget to support both candidate discovery and model updating\cite{activelearning,soap}. DFT calculations on selected configurations return relaxed structures, energies, and atomic forces.

First-principles feedback updates the generative and evaluative models during iteration. New structures expand the generator's training distribution, while energies and forces fine-tune the force field. Formation energies accumulate during exploration and are collected afterward to construct a unified final convex hull against competing phases. Progressive model updates and the final joint stability assessment link candidate discovery, data accumulation, and phase-stability determination\cite{coevolution}. A scientific agent additionally orchestrates host preparation, site substitution, and atomistic analysis, extending the workflow to doping design within specific host phases (Fig.~\ref{fig:workflow}c)\cite{atomisticskills}.

\FloatBarrier

\subsection{Evolution of the Ca--Si--O candidate distribution}\label{subsec:casio}
\begin{figure}[p]\centering
\includegraphics[width=\textwidth,height=0.72\textheight,keepaspectratio]{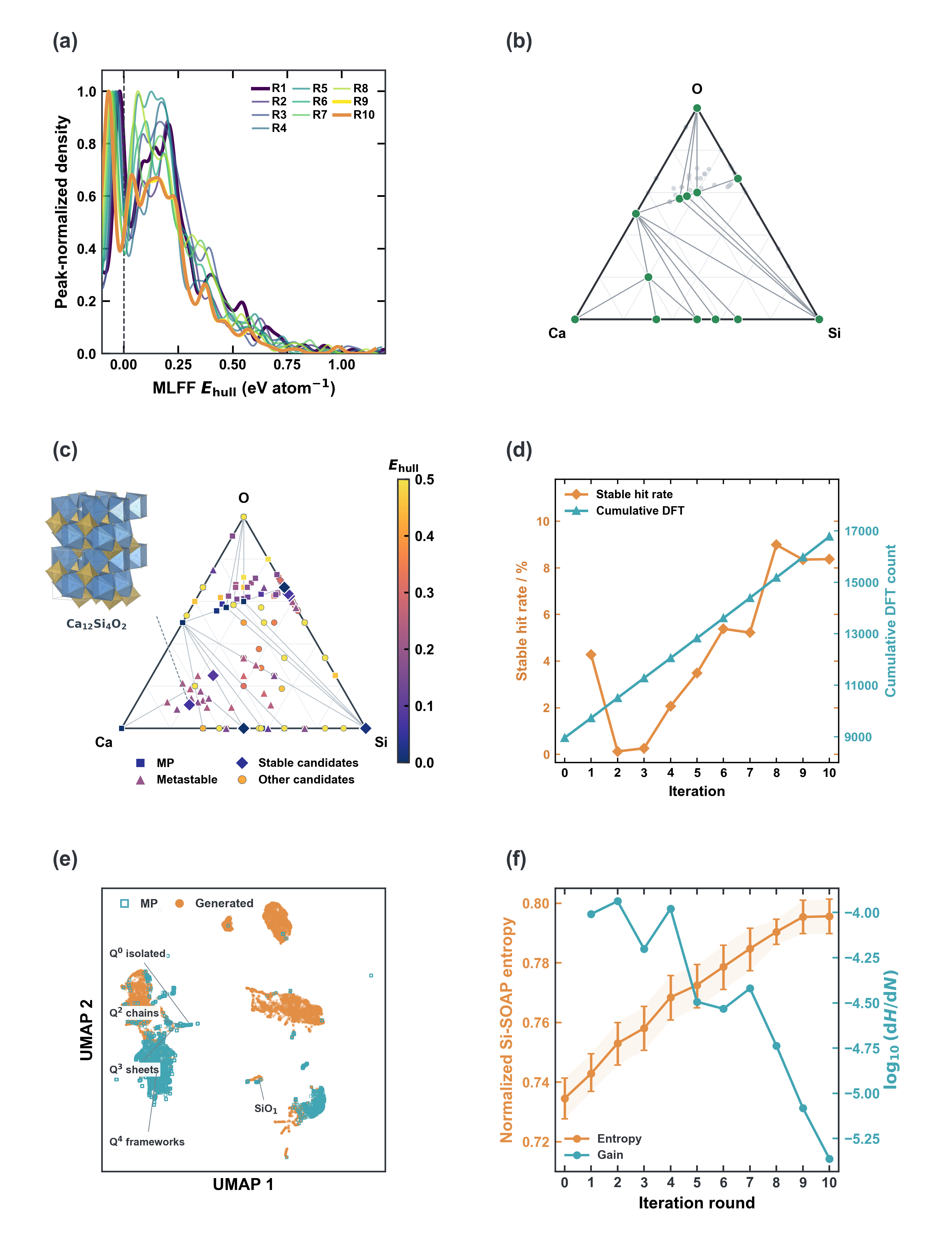}
\caption{\textbf{Evolution of energy, composition, and local-environment sampling in Ca--Si--O.} \textbf{a}, Candidate energy distributions evaluated with the final force field and fixed reference convex hull. \textbf{b}, Materials Project reference phase diagram. \textbf{c}, Reference and candidate compositions colored by energy relative to the fixed reference hull, including the oxygen-deficient Ca$_{12}$Si$_4$O$_2$ example. Squares denote reference entries; diamonds, triangles, and circles indicate selected stable, metastable, and other candidates, respectively. \textbf{d}, Per-round DFT hit rate (orange, R1--R10) and cumulative DFT record count (cyan, R0--R10). R0 denotes the initial dataset and has no hit rate. \textbf{e}, Si-centered SOAP projection and representative connectivity types. \textbf{f}, Normalized Si-SOAP entropy and gain $\log_{10}(dH/dN)$, characterizing the distribution and incremental change of local environments.}
\label{fig:casio}\end{figure}

At later stages of ternary exploration, the generated distribution becomes enriched in lower-energy candidates. Using the same final fine-tuned force field and a fixed Materials Project reference convex hull, 500 candidates per round from R1--R9 were evaluated retrospectively (Fig.~\ref{fig:casio}a). The median energy decreased from 0.126~eV~atom$^{-1}$ at R1 to 0.092~eV~atom$^{-1}$ at R9, reflecting progressive enrichment of the lower-energy region.

The actual DFT screening results show an initial decline followed by recovery in the hit rate (Fig.~\ref{fig:casio}d). The per-round hit rate dropped from 4.28\% at R1 to 0.13\% at R2, then reached 2.06\%, 5.38\%, and 8.99\% at R4, R6, and R8, respectively. R9 and R10 maintained rates of 8.35\% and 8.38\%. The cumulative number of DFT records increased from 8,959 initially to 16,775. The early decrease can be understood in terms of adaptation between the generative distribution and the evaluation model: when entering a sparsely represented region, local force-field errors may cause candidates with low predicted energies to lose their advantage after DFT evaluation. Subsequent feedback from structures, energies, and forces improves the generative prior and potential-energy representation\cite{activelearning}. The recovery in later rounds is consistent with this continuous updating process.

The composition distribution further shows exploration beyond conventional oxide stoichiometries into oxygen-deficient regions (Fig.~\ref{fig:casio}b,c). The Ca$_{12}$Si$_4$O$_2$ candidate lies in a Ca-rich, O-poor region and exhibits a Ca-rich coordination environment around Si and O. This example extends structural exploration beyond conventional combinations of silicate tetrahedra to arrangements at low oxygen concentrations.

A SOAP projection centered on Si sites links compositional expansion to local environments (Fig.~\ref{fig:casio}e)\cite{soap}. Q$^0$ isolated tetrahedra, Q$^1$ dimers, Q$^2$ chains, Q$^3$ sheets, and Q$^4$ frameworks provide structural references for common connectivity types. Generated points populate regions sparsely covered by the references. Connectivity analysis of the Ca--Si--O sites indicates that this expansion predominantly involves oxygen-deficient coordination environments, together with a smaller fraction of framework and sheet-like connections. Thus the extended distribution spans both oxygen coordination and network connectivity.

The incremental expansion of local environments slows in later rounds. In Fig.~\ref{fig:casio}f, normalized Si-SOAP entropy increases before approaching a plateau, while the cyan gain curve, $\log_{10}(dH/dN)$, generally decreases, indicating diminishing entropy contributions from additional samples in this descriptor space. Whole-structure projections and geometric distributions provide complementary sampling characteristics (Supplementary Figs.~S1--S3). As the historical reference set grows, the S.U.N. fraction decreases from 0.9783 to 0.4694 (Supplementary Fig.~S4). Together these trends characterize later-stage low-energy enrichment, decreasing incremental local diversity, and a lower fraction of cumulatively novel structures.

\FloatBarrier

\subsection{Model selection and error analysis during iterative refinement}\label{subsec:mlff}
\begin{figure}[p]\centering
\includegraphics[width=\textwidth,height=0.73\textheight,keepaspectratio]{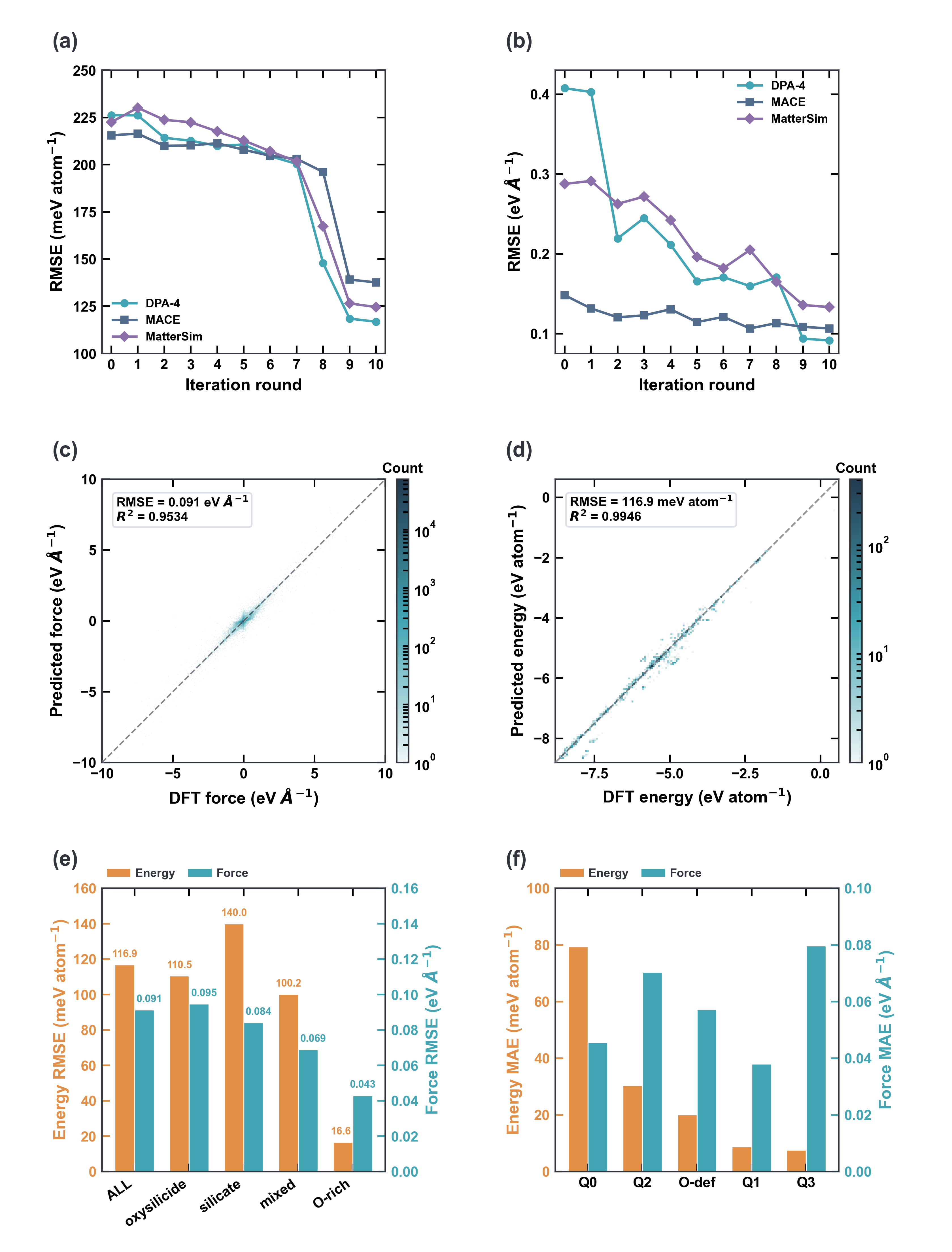}
\caption{\textbf{Machine-learning force-field evaluation across rounds, chemical categories, and local environments.} \textbf{a,b}, Energy and force root-mean-square errors of DPA-4, MACE, and MatterSim across iteration rounds. \textbf{c,d}, Distributions of predicted and DFT reference force components and per-atom energies in the training samples, with color indicating counts. \textbf{e}, Energy and force root-mean-square errors for the full dataset and chemical categories. \textbf{f}, Energy and force mean absolute errors for selected Q$^n$ and oxygen-deficient environments.}
\label{fig:mlff}\end{figure}

To compare energy-evaluation models in closed-loop silicate exploration, we tracked and compared the round-dependent prediction errors of DPA-4, MACE, and MatterSim (Fig.~\ref{fig:mlff}a,b)\cite{dpa4,mace,mattersim}. As first-principles labels were incorporated, all three models achieved lower final energy and force root-mean-square errors than initially, with architecture-dependent improvements and convergence behavior. Over the R0--R10 evaluation sequence, the force error of DPA-4 decreased from 0.4075~eV~\AA$^{-1}$ initially to 0.2191~eV~\AA$^{-1}$ at R2 and approximately 0.091~eV~\AA$^{-1}$ at R10; its energy error fell from 226.2 to approximately 116.9~meV~atom$^{-1}$. As shown in Fig.~\ref{fig:mlff}a,b, the R10 energy and force errors are approximately 138~meV~atom$^{-1}$ and 0.107~eV~\AA$^{-1}$ for MACE, and approximately 124~meV~atom$^{-1}$ and 0.137~eV~\AA$^{-1}$ for MatterSim, respectively. DPA-4 reaches the lowest energy and force errors among these models in the final round, supporting its selection for subsequent phase-stability screening.

The DPA-4 predictions and their DFT references further demonstrate the correspondence in energy and force (Fig.~\ref{fig:mlff}c,d). Atomic force components in the training samples cluster around the diagonal within the displayed range of $-10$ to $10$~eV~\AA$^{-1}$, and per-atom energies show a strong linear correspondence over $-8.5$ to $0.0$~eV~atom$^{-1}$. The two distributions describe local atomic forces and overall configurational energies, respectively: the former governs structural relaxation directions, while the latter informs candidate energy rankings. Together with the round-dependent errors, these results indicate different rates of refinement for potential-energy gradients and energy differences.

Error statistics resolved by chemical category and local silicate motif reveal structural contributions to these differences (Fig.~\ref{fig:mlff}e,f). Silicates exhibit the largest energy errors among the chemical categories, followed by oxysilicides and mixed phases, while oxygen-rich phases show the lowest energy and force errors. Silicates and oxysilicides are therefore important targets for subsequent refinement. Among local motifs, the energy mean absolute error decreases in the order Q$^0$ isolated tetrahedra, Q$^2$ chains, oxygen-deficient environments, Q$^1$ dimers, and Q$^3$ sheets. Force mean absolute errors, by contrast, are higher for sheet and chain environments and lower for isolated tetrahedra and dimers. Atomic displacements in extended networks couple the geometry of bridging oxygen atoms and bond-angle variations across neighboring tetrahedra\cite{liebau}, providing a structural interpretation of force errors in chain and sheet motifs. This multidimensional diagnosis identifies chemical categories, network connections, and local distortions relevant to force-field refinement and data acquisition in the quaternary system.

\FloatBarrier

\subsection{Extension to the Ca--Al--Si--O system}\label{subsec:casialo}
\begin{figure}[p]\centering
\includegraphics[width=\textwidth,height=0.74\textheight,keepaspectratio]{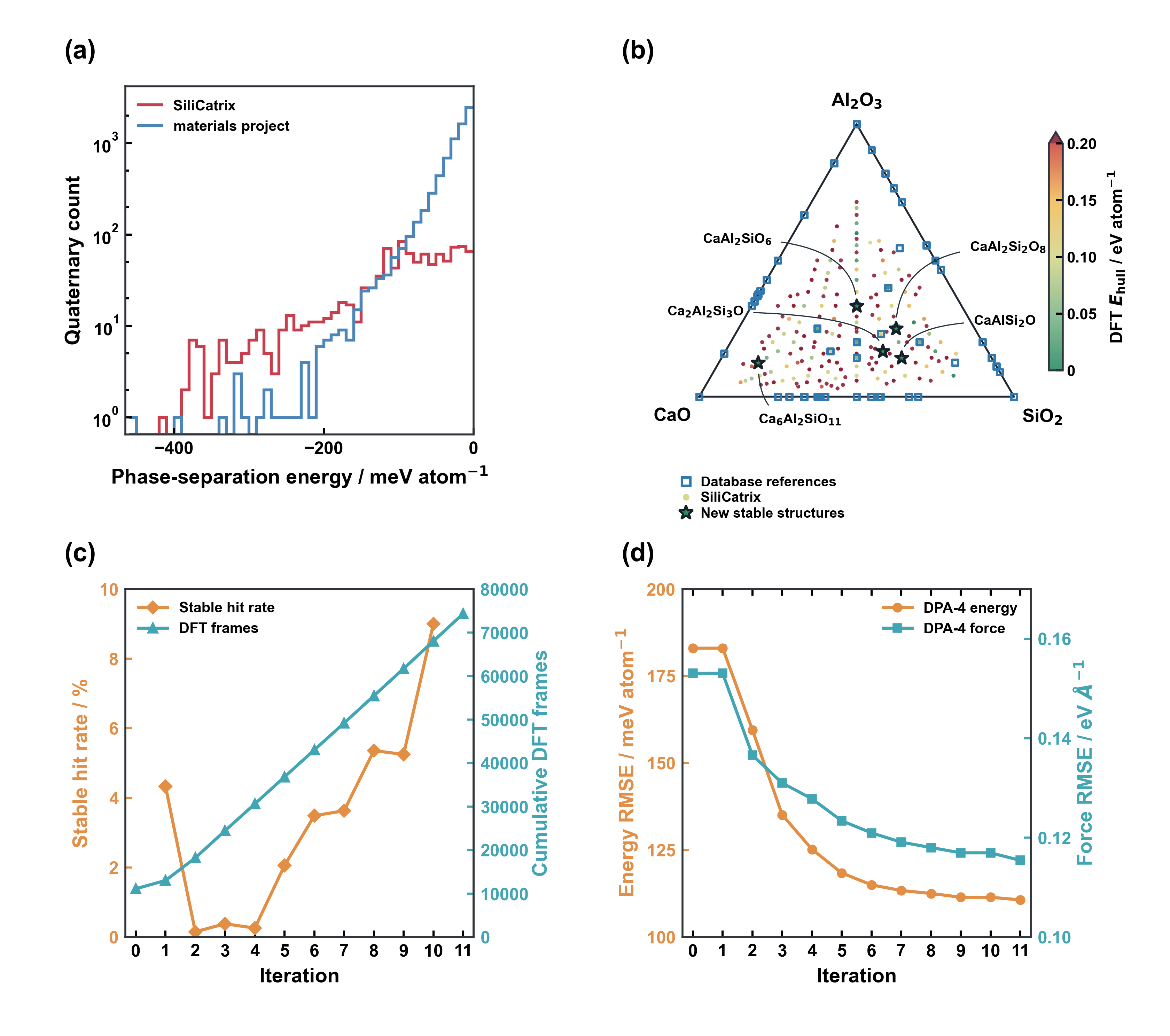}
\caption{\textbf{Quaternary candidate stability and cumulative model refinement.} \textbf{a}, Nonpositive decomposition energies of representative generated parent structures and stable quaternary Materials Project references, with counts on a logarithmic scale. \textbf{b}, Cation-composition projection colored by energy above the full joint Ca--Al--Si--O convex hull. Open squares denote references, circles generated structures, and stars the five generated hull structures. Coordinates are proportional to $N_{\mathrm{Ca}}$, $N_{\mathrm{Al}}/2$, and $N_{\mathrm{Si}}$; oxygen remains included in the convex-hull calculation. \textbf{c}, Quaternary hit rates through R10 and cumulative DFT-labeled configurations through R11. \textbf{d}, Energy and force root-mean-square errors of DPA-4 during cumulative fine-tuning on a fixed set of 3,601 frames, including lower-order boundary systems.}
\label{fig:casialo}\end{figure}

After introducing Al, SiliCatrix extends the same closed-loop architecture to the Ca--Al--Si--O chemical space. Distributions of decomposition energies for representative generated configurations and stable quaternary Materials Project references show that the candidate search reaches strongly negative values sparsely represented among references (Fig.~\ref{fig:casialo}a). Between $-400$ and $-200$~meV~atom$^{-1}$, the generated population contains 126 entries compared with 24 reference entries. Negative decomposition energies indicate an energetic advantage relative to a composition-conserving mixture of competing phases in the selected reference set. The distribution therefore identifies candidates with sizable decomposition-energy advantages.

Combining generated candidates with recalculated reference structures places five generated structures on the joint DFT convex hull: CaAl$_2$SiO$_6$, CaAl$_2$Si$_2$O$_8$, Ca$_6$Al$_2$SiO$_{11}$, Ca$_2$Al$_2$Si$_3$O, and CaAlSi$_2$O (Fig.~\ref{fig:casialo}b). The first three satisfy conventional oxide stoichiometries with Ca$^{2+}$, Al$^{3+}$, Si$^{4+}$, and O$^{2-}$; CaAl$_2$Si$_2$O$_8$ corresponds to the composition of anorthite\cite{liebau}. The latter two lie in strongly oxygen-deficient regions, with oxygen contents well below those implied by formal-valence-balanced oxide stoichiometries. These five candidates cover different Ca fractions and Al/Si ratios, bringing conventional aluminosilicates and oxygen-deficient quaternary compositions into a common stability search.

Historical exploration and cumulative fine-tuning reveal two aspects of the quaternary loop. Exploration hit rates remained low in R2--R4, increased to 2.06\% at R5, and reached 9.00\% at R10. The cumulative number of first-principles labeled configurations reached 74,339 at R11 (Fig.~\ref{fig:casialo}c). In parallel, cumulative fine-tuning was evaluated on a fixed set of 3,601 frames. Energy root-mean-square error decreased from 183.0~meV~atom$^{-1}$ at R0 to 118.4 at R5 and 110.7 at R11; force error fell from 0.1530 to 0.1234 and then 0.1154~eV~\AA$^{-1}$ (Fig.~\ref{fig:casialo}d). Total reductions were 39.5\% and 24.6\%, respectively. Most improvements on the fixed set occurred within the first five rounds, whereas the higher historical hit rates appeared later. Together, these observations support continued labeling and model refinement as a means of improving candidate screening.

The three oxide-stoichiometric candidates were further characterized by phonon and electronic-structure calculations. The phonon dispersions of CaAl$_2$Si$_2$O$_8$, CaAl$_2$SiO$_6$, and Ca$_6$Al$_2$SiO$_{11}$ show no appreciable imaginary frequencies along the sampled paths (Supplementary Fig.~S5). Independent Quantum ESPRESSO calculations yield sampled-path PBE band gaps of 4.939, 4.849, and 3.822~eV, respectively (Supplementary Fig.~S6). These results complement energetic stability on the joint convex hull with lattice-vibrational and first-principles electronic-structure characterizations, highlighting the wide-band-gap character of the three candidates.

\FloatBarrier

\subsection{Agent-guided selection of dopants and substitution sites}\label{subsec:doping}
\begin{figure}[p]\centering
\includegraphics[width=\textwidth,height=0.79\textheight,keepaspectratio]{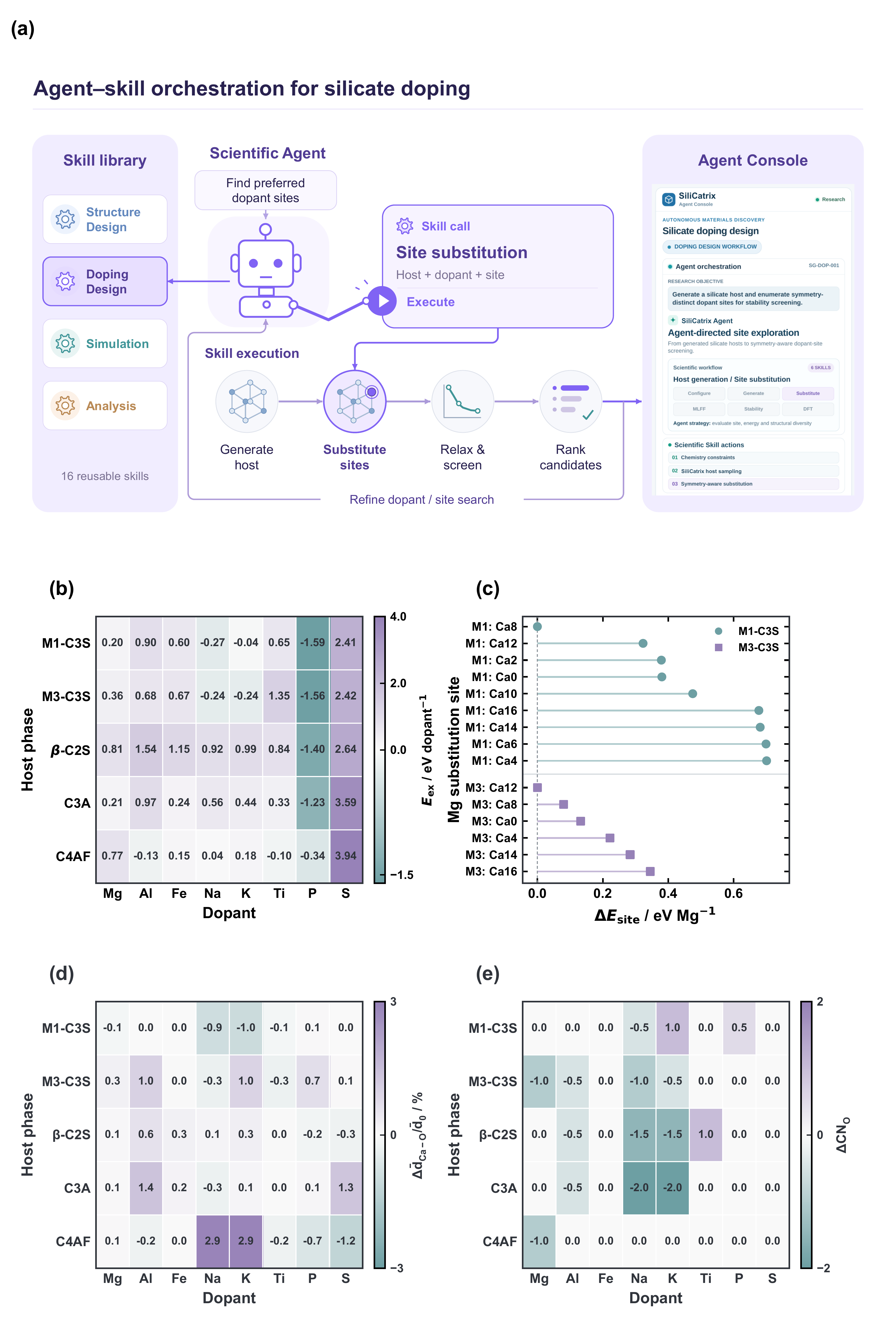}
\caption{\textbf{Agent-orchestrated dopant screening and local structural responses.} \textbf{a}, Skill library, agent-triggered substitution, execution sequence, and search feedback. \textbf{b}, Lowest tested exchange energies per dopant atom for Mg, Al, Fe, Na, K, Ti, P, and S in five host models; compensation may involve multiple atoms of a given dopant species. \textbf{c}, Mg substitution energies relative to the lowest tested site within each C$_3$S polymorph. \textbf{d}, Relative changes in mean lengths of paired and retained local Ca--O contacts, with equal weights for local Ca centers. \textbf{e}, Mean changes in the number of oxygen neighbors within 3.2~\AA{} of substitution centers. Panels d and e use the same 40 selected configurations and fixed-cell relaxed structures as panel b; fractional coordination changes arise from averaging over substitution centers. Cyan and purple denote negative and positive values in b, d, and e, and M1 and M3 in c, respectively. C$_3$S, C$_2$S, C$_3$A, and C$_4$AF denote Ca$_3$SiO$_5$, Ca$_2$SiO$_4$, Ca$_3$Al$_2$O$_6$, and Ca$_4$Al$_2$Fe$_2$O$_{10}$, respectively.}
\label{fig:doping}\end{figure}

The scientific agent extends exploration from phase space to lattice substitutions within specific hosts. The interface organizes 16 reusable atomistic computational skills into four categories: structural design, doping design, simulation, and analysis (Fig.~\ref{fig:doping}a)\cite{atomisticskills}. Substitution tasks invoke host-supercell preparation, enumeration of inequivalent sites, generation of charge-compensated configurations, constrained relaxation, and energy ranking in sequence, orchestrating multistep modeling and computation into a continuous workflow.

Under a consistent universal pretrained DPA potential and oxide-reservoir convention, eight dopant species show pronounced differences in exchange energies across five clinker hosts (Fig.~\ref{fig:doping}b). The exchange energies of P are negative throughout, ranging from $-1.59$~eV per dopant atom in M1-C$_3$S to $-0.34$~eV in C$_4$AF, whereas those of S are positive, between 2.41 and 3.94~eV. In these configurations, P and S substitute for Si in silicate hosts and Al in C$_3$A and C$_4$AF, with Ca vacancies providing formal-valence compensation. Thus, the negative exchange energies of P indicate favorable compensated substitution reactions relative to the selected oxide reservoirs, while S substitution incurs higher energetic costs.

The preferences of Na and K depend on the host: both have negative exchange energies in M1-C$_3$S and M3-C$_3$S and positive values in $\beta$-C$_2$S and C$_3$A. In the alkali-metal configurations, two monovalent atoms replace two Ca atoms, accompanied by an oxygen vacancy for compensation. C$_3$S contains oxygen sites not bonded to Si, giving it oxygen environments different from those in $\beta$-C$_2$S\cite{alite,reactivity}. This provides a crystal-chemical basis for understanding the different accommodation of substitution--vacancy complexes in these hosts. Exchange-energy comparisons therefore depend jointly on the dopant, substitution site, and compensation environment.

Inequivalent sites within the same host also show resolvable energy differences (Fig.~\ref{fig:doping}c). Mg substitution across nine representative M1 Ca sites and six M3 Ca sites yields relative-energy spans of approximately 0.70 and 0.35~eV/Mg, respectively. The lowest tested energies correspond to M1-Ca8 and M3-Ca12 in the input structures, with the energy span in M1 approximately twice that in M3. At fixed dopant and host composition, this variation resolves substitution preferences down to specific lattice sites.

Local geometries of the same 40 selected configurations reveal two types of structural accommodation (Fig.~\ref{fig:doping}d,e). Na and K increase the mean lengths of paired, retained neighboring Ca--O contacts in C$_4$AF by approximately 2.9\%, while S reduces them by approximately 1.2\%. K substitution shortens these contacts by approximately 1.0\% in M1-C$_3$S but lengthens them by approximately 1.0\% in M3-C$_3$S. The mean number of O neighbors within 3.2~\AA{} of substitution centers decreases by 2 in Na- or K-doped C$_3$A and by 1.5 in $\beta$-C$_2$S, but remains unchanged in C$_4$AF. The first two host types mainly accommodate substitution through a reduction in oxygen neighbors around the substituted centers, whereas C$_4$AF shows elongation of retained surrounding Ca--O contacts. Oxygen vacancies and relaxation displacements in alkali-metal configurations contribute jointly to these responses, linking aliovalent compensation to changes in local distances and coordination. Exchange energies, site preferences, and local geometry thus provide complementary descriptions of host-dependent dopant accommodation.

\FloatBarrier

\section{Conclusions}\label{sec:conclusions}
SiliCatrix integrates conditional crystal generation, machine-learning force-field relaxation, first-principles feedback, and agent-guided dopant screening in a continuous computational workflow. Ten rounds of Ca--Si--O exploration enriched low-energy candidates and improved first-principles hit rates at later stages, while expanding sampling into oxygen-deficient compositions and sparsely represented local environments. The joint Ca--Al--Si--O convex hull identified five generated stable candidates, and cumulative fine-tuning reduced the energy and force root-mean-square errors on a fixed evaluation set by 39.5\% and 24.6\%, respectively. Screening eight dopant species across five clinker hosts revealed host-dependent exchange energetics, site preferences, and mechanisms of local structural accommodation. Together, these results connect structure discovery, model refinement, and targeted substitution design into a reusable approach for computational exploration and modification of silicate materials.

\section{Methods}\label{sec:methods}
\subsection{Chemical spaces and reference structures}\label{subsec:chem-space}
The discovery calculations cover Ca--Si--O and Ca--Al--Si--O, including elemental and lower-order compositional boundaries. Seed structures were obtained from fixed local snapshots of Materials Project and Alexandria\cite{materialsproject,alexandria} and recalculated using the project's DFT protocol. Reference and generated candidates were combined according to the chemical space and energetic reference relevant to each analysis. Whole-structure distribution analyses in Supplementary Figs.~S1--S3 use a broader archived population containing generated records from Ca--Si--O, Al--Si--O, and Ca--Al--Si--O, distinct from the Si-centered projection population in Fig.~\ref{fig:casio}e.

\subsection{Domain adaptation and conditional generation}\label{subsec:generator}
SiliCatrix is initialized from official pretrained MatterGen weights\cite{mattergen}. The adaptation dataset consists of recalculated calcium silicate and calcium aluminosilicate structures, including lower-order boundary compositions. The initial adapted model is denoted R0. Subsequent updates incorporate DFT-evaluated structures and continue training from the preceding model. Training and validation sets are partitioned by structural prototype or similarity groups.

Generation conditions specify composition and target energy relative to the reference convex hull, with energy targets of 0.0, 0.2, and 0.6~eV~atom$^{-1}$. Al-containing generation additionally specifies the Al cation fraction and Si/Al ratio. Under the reference allocation, 300, 399, and 300 candidates are generated for Al cation fractions below 0.15, between 0.15 and 0.35, and above 0.35, respectively, with energy targets sampled within each region.

\subsection{Structure screening and selection of DFT candidates}\label{subsec:mlff-select}
Generated structures first undergo cell-validity and interatomic-distance checks and are then relaxed. Structural comparisons use pymatgen StructureMatcher\cite{pymatgen}, with a length tolerance of 0.20, site tolerance of 0.30, and angular tolerance of 5$^{\circ}$. Candidate selection considers predicted energy relative to the reference convex hull, structural novelty, local-environment information, and disagreement among independently fine-tuned force fields. Selected structures provide DFT-labeled configurations for subsequent updates.

The initial Ca--Si--O dataset for Fig.~\ref{fig:casio}d contains 8,959 DFT records. The numbers of new records in R1--R10 are 771, 780, 770, 775, 775, 780, 785, 790, 790, and 800, bringing the cumulative total to 16,775. The corresponding hit counts are 33, 1, 2, 16, 27, 42, 41, 71, 66, and 67. Each per-round hit rate equals the number of hits divided by the number of new DFT records in that round, multiplied by 100\%. R0 has no hit rate. Cumulative counts include the initial dataset. Figure~\ref{fig:casialo}c uses a separate Ca--Al--Si--O exploration record, reaching 74,339 labeled configurations at R11, with hit rates reported through R10.

\subsection{First-principles energies and phase stability}\label{subsec:dft}
Energies for closed-loop discovery were computed using VASP\cite{vasp}, the projector-augmented-wave method, and the PBE exchange-correlation functional\cite{pbe}. The plane-wave cutoff was 520~eV. The Ca$_{\mathrm{sv}}$ potential includes the Ca 3s and 3p states as valence electrons, while standard PAW potentials were used for Si, Al, and O. The reciprocal-space grid spacing was 0.25~\AA$^{-1}$. Metallic calculations used a spacing of 0.18~\AA$^{-1}$ and Methfessel--Paxton smearing of 0.1~eV, while insulating static calculations used the tetrahedron method with Bl\"ochl corrections. Electronic and ionic convergence thresholds were $10^{-6}$~eV and 0.02~eV~\AA$^{-1}$, respectively.

After relaxation, static energy evaluation, and deduplication, all candidates were collected. At the end of exploration, formation energies of the full candidate and reference sets were combined to construct the final joint phase diagram. For composition $\mathbf{x}$, the energy above the hull is
\begin{equation}
E_{\mathrm{hull}}(\mathbf{x})=E(\mathbf{x})-E_{\mathrm{hull}}^{\mathrm{joint}}(\mathbf{x}),
\end{equation}
where the second term is the minimum energy of a composition-conserving mixture drawn from the joint set of references and candidates. Hull vertices have zero excess energy within numerical tolerance. Signed energies relative to a reference hull in Fig.~\ref{fig:casio}a,c instead use the fixed Materials Project hull and may therefore be negative. Stability on the joint DFT convex hull is determined using the zero-excess-energy criterion described above.

\subsection{Decomposition energy and quaternary projection}\label{subsec:fig4-method}
The decomposition energy in Fig.~\ref{fig:casialo}a is defined per atom as
\begin{equation}
E_{\mathrm{sep}}=E_{\mathrm{target}}-E_{\mathrm{competing\ mixture}},
\end{equation}
where the energy of the competing mixture is minimized at fixed overall composition after entries with the same composition as the target are excluded. Each generated parent structure is represented by its lowest-energy final or recorded configuration. The plotted population is restricted to nonpositive decomposition energies and compared with stable quaternary Materials Project entries. This analysis uses the archived MP competing-phase reference and MP2020 energy compatibility convention, 10~meV~atom$^{-1}$ bins, and a logarithmic count scale.

The joint convex hull in Fig.~\ref{fig:casialo}b is constructed from the project's DFT reference and candidate sets in the full four-element composition space. The two-dimensional projection normalizes the cation equivalents $N_{\mathrm{Ca}}$, $N_{\mathrm{Al}}/2$, and $N_{\mathrm{Si}}$ to a sum of one; oxygen remains an independent variable in the underlying stability calculation. The color scale is capped at 0.20~eV~atom$^{-1}$, with higher values indicated by extension of its upper end.

\subsection{Generation statistics and local-environment analysis}\label{subsec:metrics}
Validity denotes passing cell and geometry checks. Uniqueness denotes the absence of duplicates within the current generation batch, while novelty is evaluated relative to seed structures and earlier rounds. The stable, unique, and novel (S.U.N.) screening criterion requires all three conditions simultaneously\cite{mattergen}. In the historical Ca--Si--O statistics of Supplementary Fig.~S4, stability is defined by an energy below 0.10~eV~atom$^{-1}$ relative to the fixed reference convex hull, evaluated with the final force field. The reference for novelty expands with each successive round.

The archived Si-centered projection uses SOAP descriptors\cite{soap} with O, Al, Si, and Ca channels, a cutoff radius of 5~\AA{}, $n_{\max}=6$, $l_{\max}=4$, Gaussian width of 0.5~\AA{}, and $L_2$ normalization. Reference and generated Si sites in Fig.~\ref{fig:casio}e share a common UMAP projection. The Si--O contact threshold is 2.20~\AA{}. A Q$^n$ label requires four oxygen neighbors around Si; the number of bridging oxygen atoms then determines $n$. Chain, sheet, and framework motifs are identified from periodic network connectivity.

Supplementary Fig.~S1 instead uses SOAP descriptors averaged over all atomic centers in each saved structure, including Si-free structures. During fitting, descriptors were rounded to six decimal places and equivalent entries were merged regardless of source to reduce duplication weights; all input frames were then mapped back into the common embedding. The archived pipeline first retains 50 principal components, then applies UMAP with 25 neighbors, minimum distance 0.15, 400 training epochs, and random seed 20261028. The population contains 2,230 reference frames and 143,013 generated frames, with repeated frames retained in the statistics. Symmetry analysis uses a distance tolerance of 0.1~\AA{} and angular tolerance of 5$^{\circ}$; unassigned entries are retained as a separate category. Geometric distributions are normalized separately for each source population.

\subsection{Machine-learning force-field error analysis}\label{subsec:mlff-test}
Energies are normalized per atom, while force statistics use Cartesian components. For prediction errors $\epsilon_i$,
\begin{equation}
\mathrm{RMSE}=\sqrt{M^{-1}\sum_{i=1}^{M}\epsilon_i^2},\qquad
\mathrm{MAE}=M^{-1}\sum_{i=1}^{M}|\epsilon_i|.
\end{equation}
Round-dependent comparisons of ternary models use the archived R0--R10 evaluation records. Figure~\ref{fig:mlff}a,b compares energy and force root-mean-square errors among models; c,d compares predictions and DFT references in training samples; and e,f resolves errors by chemical category and local environment, respectively. Panels a--e use RMSE, while panel f uses MAE.

Figure~\ref{fig:casio}a displays the candidate energy distributions across rounds. Panel f reports normalized local-environment descriptor entropy and the corresponding gain curve.

The Ca--Al--Si--O evaluation in Fig.~\ref{fig:casialo}d uses untransformed cumulative fine-tuning records from R0--R11. Every round uses the same 3,601 test frames containing 46,106 atoms, including lower-order boundary systems; the subset containing all four elements consists of 3,423 frames. R1 and R10 inherit weights selected in the previous stage. Panel d corresponds to cumulative fine-tuning experiments, whereas the hit rates in panel c refer to historical production models from each round; the two sets of model records are stored separately.

\subsection{Agent-guided substitution and doping energetics}\label{subsec:doping-metrics}
The workflow organizes computational skills into structural design, doping design, simulation, and analysis. Host selection and symmetry analysis identify candidate sites; substitution and configuration enumeration construct defects; relaxation, energy evaluation, and local-environment analysis support candidate ranking. Figure~\ref{fig:doping}a illustrates this coordination.

Doping calculations use the universal pretrained potential DPA4-Plus-OMat24-v20260805 to cover the selected dopant elements. Model provenance and checkpoint hashes are retained in the source-data archive. M1- and M3-C$_3$S are constructed as 216-atom supercells from Pc and Cm average structures or subcells, respectively. The $\beta$-C$_2$S, C$_3$A, and ordered C$_4$AF models contain 224, 264, and 144 atoms, respectively. Defect calculations keep the cell fixed and relax internal coordinates to a maximum-force threshold of 0.04~eV~\AA$^{-1}$. For M1 and M3, the lowest-energy tested pristine structures serve as references.

For a defect containing $n_{\mathrm{dop}}$ substitutional dopant atoms, the exchange energy is
\begin{equation}
E_{\mathrm{ex}}=\frac{E_{\mathrm{defect}}-E_{\mathrm{host}}+\sum_r c_rE_r}{n_{\mathrm{dop}}},
\qquad \Delta N_\alpha+\sum_r c_r n_{\alpha,r}=0,
\end{equation}
where the second relation enforces conservation of each element $\alpha$. Positive $c_r$ denotes a reservoir product, and negative $c_r$ a reactant. The reservoirs are CaO, MgO, Al$_2$O$_3$, Fe$_2$O$_3$, SiO$_2$, TiO$_2$, Na$_2$O, K$_2$O, P$_2$O$_5$, and CaSO$_4$, all evaluated with the same DPA weights. S exchange uses the CaSO$_4$--CaO channel. Internal coordinates of reservoirs are relaxed during volume searches at constrained cell shapes. Compensating configurations are constructed from formal-valence stoichiometry, and their exchange energies are evaluated using the specified reservoir reactions; the oxygen chemical-potential contributions cancel in these reactions.

Figure~\ref{fig:doping}b retains the lowest tested configuration for each of 40 host--dopant combinations. Each configuration contains a single dopant species, though compensation may require multiple atoms of that species. The Mg site scan is defined by
\begin{equation}
\Delta E_{\mathrm{site},i}=\frac{E_i-\min_j E_j}{n_{\mathrm{Mg}}},
\end{equation}
where comparisons are made at fixed host and composition, retaining all nine representative M1 Ca sites and six M3 Ca sites.

The same 40 selected configurations are used for local geometry. Local Ca centers are defined as retained and unsubstituted Ca atoms within 5.0~\AA{} of any substitution site in the pristine geometry. Figure~\ref{fig:doping}d selects reference Ca--O contacts within 3.2~\AA{} of these centers, excluding contacts to removed O atoms. Retained atom pairs are matched between pristine and doped structures, and periodic vectors are updated using minimum-image displacements of the matched atoms. Contact lengths are first averaged within each Ca center and then across local Ca centers with equal weighting; the plotted response is $100(\bar d-\bar d_0)/\bar d_0$. Figure~\ref{fig:doping}e separately counts oxygen neighbors within 3.2~\AA{} of pristine substitution centers and their counterparts after doping, averaging the differences over substitution centers. The same geometric cutoffs are applied across all elements. All 40 doped configurations are relaxed within their corresponding pristine cells, and the two metrics quantify changes in local contact lengths and oxygen-neighbor counts.

\subsection{Phonon and electronic-structure characterization}\label{subsec:phonon-bands}
Phonon calculations were carried out using Phonopy\cite{phonopy}. Before finite displacements, atomic positions and the full cell were reoptimized at zero external pressure, followed by displacements of $\pm0.010$~\AA{}. All phonon branches were plotted along continuous fractional-$q$ paths. The phonon calculations used forces from the interatomic potential without nonanalytic corrections. Maximum differences in frequency between the two largest tested supercells were 0.02119, 0.18769, and 0.10808~THz for the three structures, respectively; the latter two exceed the 0.05~THz comparison reference in the archive.

Electronic bands were calculated using Quantum ESPRESSO\cite{qe}, PBE, and scalar-relativistic PAW pseudopotentials. Wave-function and charge-density cutoffs were 60 and 480~Ry, respectively, with a $4\times4\times4$ self-consistent $k$-point grid. These calculations used the original VASP-relaxed geometry, rather than the reoptimized geometry used for phonons. Each custom continuous path comprised 201 points, including connecting segments. The sampled valence-band maximum of each structure was set to zero energy. Reported gaps are sampled-path Kohn--Sham gaps under the specified PBE settings.

\end{document}